\documentclass[11pt,a4paper]{article}

\usepackage[utf8]{inputenc}
\usepackage[T1]{fontenc}
\usepackage{lmodern}
\usepackage[margin=1in]{geometry}
\usepackage{graphicx}
\usepackage{amsmath,amssymb}
\usepackage{siunitx}
\usepackage[numbers,sort&compress]{natbib}
\usepackage{csquotes}
\usepackage[hidelinks,pdfusetitle]{hyperref}

\DeclareRobustCommand{\JournalTitle}[1]{\emph{#1}}

\title{Numerical Optimization of Buried-Stressor-Induced Photonic Defect Microcavities with Site-Controlled Quantum Dots}
\author{%
  Martin Podhorsky\textsuperscript{1},
  Phillip Manley\textsuperscript{2},
  Sven Rodt\textsuperscript{1},\\
  Martin Hammerschmidt\textsuperscript{2,$\dagger$},
  and Stephan Reitzenstein\textsuperscript{1,*}\\[0.6em]
  \small \textsuperscript{1}Institut für Physik und Astronomie,
  Technische Universität Berlin,\\
  \small Hardenbergstraße 36, D-10623 Berlin, Germany\\
  \small \textsuperscript{2}JCMwave GmbH,
  Bolivarallee 22, D-14050 Berlin, Germany\\[0.4em]
  \small \textsuperscript{$\dagger$}\href{mailto:martin.hammerschmidt@jcmwave.com}{martin.hammerschmidt@jcmwave.com},
  \textsuperscript{*}\href{mailto:stephan.reitzenstein@tu-berlin.de}{stephan.reitzenstein@tu-berlin.de}%
}
\date{}

\begin{document}
\maketitle

\begin{abstract}
Site-controlled quantum dots offer a promising route towards scalable and deterministic quantum light sources. The buried stressor epitaxial growth method provides a particularly attractive approach, as it enables the spatial control of quantum dot nucleation while simultaneously inducing an intrinsic height modulation that can be exploited for a photonic-defect-based 3D light confinement in planar microcavities. In this work, we optimize such self-induced photonic defect microcavities with site-controlled quantum dots through combined experimental morphological characterization and rigorous numerical simulations. The intrinsic buried-stressor-induced photonic defect geometry is characterized using confocal laser-scanning microscopy and atomic force microscopy, providing experimentally derived structural parameters for the optical model. Based on these geometries, we perform a comprehensive optimization of the cavity design, investigating the influence of the buried stressor and cavity configurations on the quality factor, Purcell factor, and photon extraction efficiency. Two different top material systems, SiO$_{2}$/Si$_{3}$N$_{4}$ and Al$_{0.9}$Ga$_{0.1}$As/GaAs, of the distributed Bragg reflector based microcavity are compared to identify suitable configurations for efficient photon extraction. Furthermore, the optimized structures exhibit strongly confined resonant modes localized within the active region and show considerable tolerance to lateral emitter displacement. These results establish the potential of buried-stressor-induced photonic defect cavities as an intrinsically aligned platform for combining site-controlled quantum dots with optimized optical resonators, enabling a pathway towards scalable and monolithically integrated cavity-coupled quantum light sources and microlasers.

\end{abstract}

\section{Introduction}

Semiconductor quantum dots (QDs) have emerged as one of the key material platforms for both classical and quantum photonics. Their spectrally tunable emission, low transparency current densities, and excellent thermal stability make them promising candidates for gain media in semiconductor lasers~\cite{Bowers_QDlaserReview, Lv:23, KIM2024173823}. Furthermore, their ability to generate highly indistinguishable single photons and entangled photon pairs on demand offers significant potential for applications in photonic quantum information technology\cite{OBrien2009PhotonicQT, HeindelSPS}. Coupling QDs to optical microcavities can enhance spontaneous emission into a selected cavity mode and improve photon extraction~\cite{Moody_RoIQP}. Notable examples include micropillars~\cite{Dousse_2008_PRL_micropillar, SR_MicropillarRev, Ding_2016_PRL_micropillar, Madigawa2025pillar}, circular Bragg grating (CBG) resonators~\cite{Davanco_2011_APL_cbg, Sapienza2015_ncomms_cbg, RickertACS}, nanobeam and waveguide cavities \cite{Hansen_2008_RPL_PCwaveguide, Ohta2011_APL_PCnanobeam, Makhonin2014_NL_waveguide, Zhou_2024_MQT_waveguide, Song2025nanobeam}, as well as photonic defect cavities~\cite{ReviewQ_microcavities, MichlerSPSDefect, SCQD_las, Ding2025_NP_defectOpenCavity}, with each offering different trade-offs in optical confinement, cavity loss, and outcoupling efficiency. The resulting enhancement of light--matter interaction is then determined by the individual cavity parameters, as well as the spatial and spectral overlap between the QD emitter and the cavity mode~\cite{Gerard_1998_PRL, Lodahl2015_RMP}.

The integration of self-assembled QDs into optical cavities remains challenging due to the inherent variations in their size, shape, and composition, which lead to inhomogeneous broadening of their emission energies~\cite{Perret2000 ,Mezrag2016}. Furthermore, their stochastic nucleation makes it difficult to spatially align individual QDs at the field maximum of the cavity mode in nanophotonic resonators with tightly confined optical modes, where an emitter displacement of only a few tens of nanometers from the field maximum can substantially reduce both Purcell enhancement and photon extraction efficiency (PEE)~\cite{Rickert_CBG_OE,li2023bright, MadigawaDonges}.

Site-controlled quantum dots (SCQDs) offer a route to reproducible, high-yield fabrication of quantum photonic devices by achieving QD nucleation at predefined sites on the substrate, thereby facilitating alignment of each emitter with the optical field maximum of its cavity mode, where light--matter interaction is strongest. Several approaches have been developed to achieve SCQD growth, including epitaxy on nanohole-patterned substrates~\cite{Atkinson2008_APL, Faure_2011, SchneiderNanohole,ZhouSala2026_InAsQDs_DE_MOCVD}, growth in inverted pyramidal recesses~\cite{PellSCQDPyr, JuskaPelluchi_QTwithSCGaAsQDs}, in-situ laser-induced growth~\cite{Wang2025APL}, via apex-selective growth on truncated nanopyramids~\cite{Madera_2026_ACS_SCQD_pyr_apex}, or strain engineering with buried stressors~\cite{Stritt2}. In particular, the buried-stressor technique offers great versatility for the development of quantum photonic devices, enabling the realization of single-photon sources~\cite{GrosseAPL, Gaur2026}, including electrically driven devices~\cite{eSCQD}, as well as few-QD microlasers in micropillar~\cite{KaganskiSCQDlaser} and photonic defect cavities~\cite{SCQD_las}.

\begin{figure}[h!]
    \centering
    \includegraphics[width=0.75\linewidth]{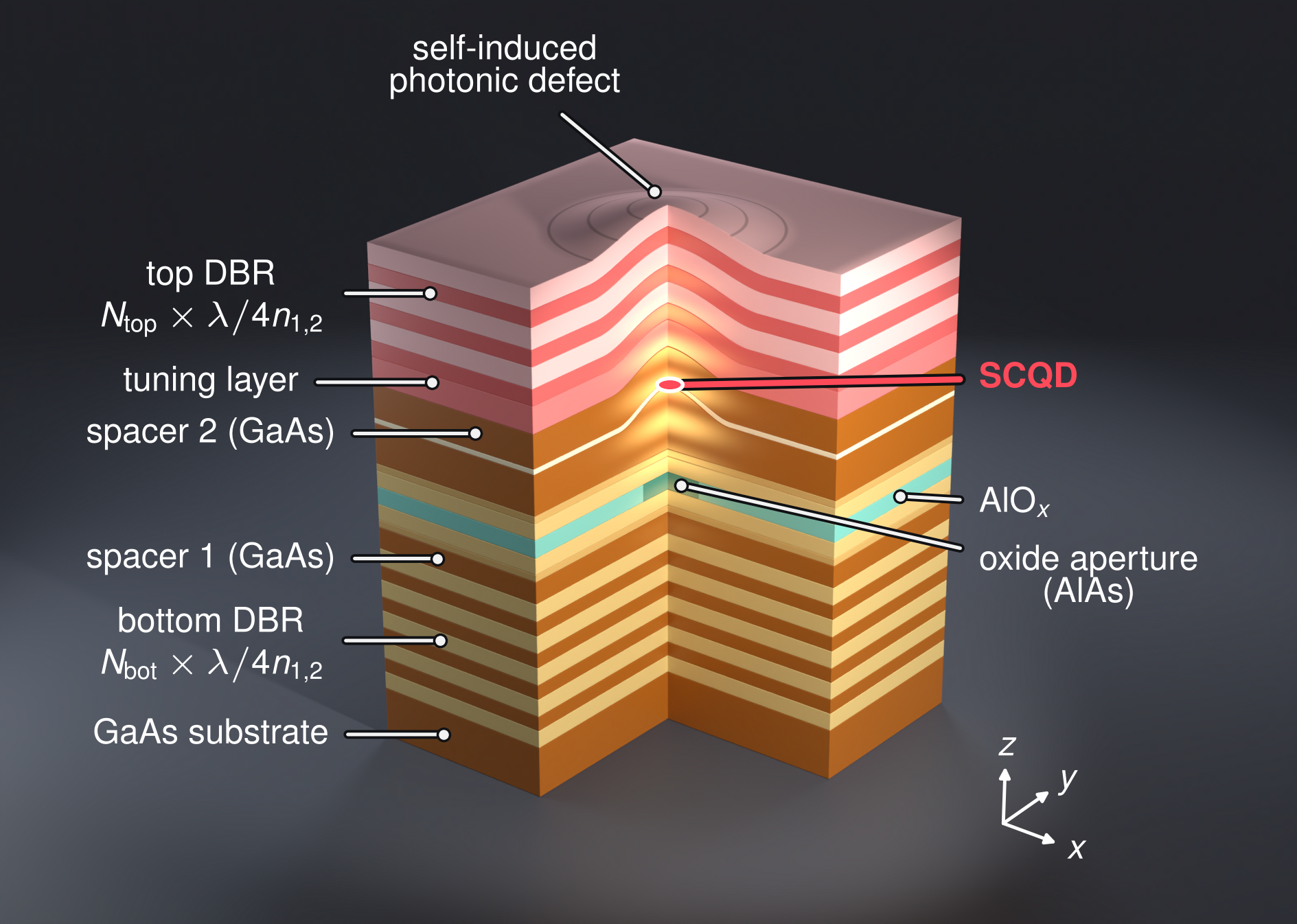}
   \caption{Schematic depiction of the simulated SCQD-microcavity structure, describing the individual regions. Both the position of the SCQDs and the morphology of the photonic defect are defined by the underlying oxide aperture. The buried stressor and SCQDs are embedded within the cavity structure, sandwiched between the top and bottom DBR mirrors.}
    \label{schematics}
\end{figure}

In this work, we investigate and optimize self-induced photonic defect microcavities that form during the epitaxial growth of SCQDs using the buried-stressor technique. The schematics of the cavity structure is shown in Fig.~\ref{schematics}. By locally modifying the surface strain distribution, this approach not only controls the nucleation position and number of QDs~\cite{MP_BS} but also influences the formation of the surrounding photonic defect structures~\cite{SCQD_las}. We characterize the intrinsic defect geometry using confocal laser-scanning microscopy (CLSM) and atomic force microscopy (AFM) and use the measured structural parameters as inputs to numerical optical simulations. We systematically examine how the oxide aperture width, spacer layer thicknesses, and distributed Bragg reflector (DBR) configurations influence the cavity quality~$(Q)$ factor, Purcell~($F_{\mathrm{p}}$) factor, and PEE. In particular, we compare SiO$_2$/Si$_3$N$_4$ and Al$_{0.9}$Ga$_{0.1}$As/GaAs top DBR mirrors to identify configurations that favor efficient photon extraction. The optimized designs support resonant modes that are strongly confined within the active region and retain effective emitter--cavity coupling under lateral emitter displacement. The intrinsic alignment of the photonic defect and the SCQD nucleation site, together with control over the SCQD number, offers a route to scalable monolithic integration of cavity-coupled single-photon sources and few-QD microlasers on the same chip.

\section{Nano-optical Model \& Numerical Method}

In the following, we describe the nanophotonic model of the buried-stressor-induced photonic defect microcavity and the numerical methods used to evaluate its optical properties. We then outline the Bayesian optimization procedure used to refine the cavity design.

\subsection{Nanophotonic Model}

We model the SCQD microcavity as an isolated growth defect embedded in a multilayer structure that extends infinitely in the $x$--$y$ plane. The layers are stacked along the growth direction ($z$), with a semi-infinite substrate below and a semi-infinite air region above. Transparent boundary conditions allow outgoing waves to leave the computational domain without spurious reflections. Reflections from within the substrate and lateral emission are neglected. The photonic defect and the SCQDs are located between the bottom and top DBR mirrors, which provide vertical optical confinement [Fig.~\ref{schematics}]. The local deformation induced by the buried stressor provides lateral photonic confinement self-aligned to the position of the SCQDs. We describe this deformation by a parabolic height profile parameterized by its peak height and its width at zero elevation. The overgrown layers retain the parabolic profile, with progressively greater widths and lower curvatures. The SCQD layer is omitted from the structural model because its morphology is poorly defined and its small optical thickness is expected to have a negligible effect on the calculated optical response. Emission from an SCQD is represented by the source term described below.

The cylindrical symmetry of the cavity allows the three-dimensional (3D) electromagnetic problem to be decomposed into independent two-dimensional (2D) problems, one for each azimuthal order. The full electromagnetic response is reconstructed by summing the contributions from the relevant orders. We use the finite-element method (FEM) software JCMsuite to solve the time-harmonic Maxwell equations for both eigenmode and source-driven problems~\cite{Pomplun_Burger_Zschiedrich_Schmidt_2007}. This approach is well suited to layered nanophotonic structures such as vertical-cavity surface-emitting lasers (VCSELs)~\cite{Pomplun_2010}, micropillar resonators~\cite{Bremer:22}, and CBG resonators~\cite{Gain_eCBG}. The eigenmode analysis yields the complex resonance wavelengths of a set of cavity modes. We identify the lowest-order emission mode and derive its $Q$~factor from its complex resonance wavelength.

In the source-driven simulations, we model the SCQD as a point dipole and perform separate calculations for its two orthogonal dipole orientations in the growth plane. We omit the out-of-plane orientation because the corresponding optical transition is strongly suppressed in these SCQDs. The simulations are evaluated at the real part of the complex resonance wavelength, and the $F_{\mathrm{p}}$ and free-space emission are averaged over the two in-plane orientations. A near-to-far-field transformation of the field in the air region yields the angular emission pattern. We integrate the far-field power over the collection cone corresponding to a numerical aperture (NA) of 0.3 to represent the acceptance angle of the collection optics, such as an optical fiber. The $F_{\mathrm{p}}$ is defined as the ratio of the total power emitted by the dipole in the cavity structure to that emitted by the same dipole in a homogeneous medium with the refractive index of the material surrounding the emitter.

Transparent boundary conditions are implemented using adaptive perfectly matched layers (PMLs), with the numerical error introduced by the PMLs kept below $10^{-4}$. The azimuthal expansion is truncated at an order selected to keep the corresponding truncation error below $10^{-4}$. The finite-element mesh has a maximum element length of 300~nm and uses polynomial degrees ranging from 4 to 6. Convergence studies confirm that the relative numerical errors in the calculated $Q$ factor and emission are below $0.2\%$.

Table~\ref{tab:refractive_index} lists the refractive indices used in the simulations. Material dispersion is neglected. The cryogenic refractive indices of Si$_3$N$_4$ and SiO$_2$ are taken from Ref.~\cite{ChiragChirp}. The refractive indices of Al$_{0.9}$Ga$_{0.1}$As, AlAs, and GaAs are obtained using the model by Jenkins et al.~\cite{Jenkins_refIndex}. For the compositionally graded AlGaAs layer, we use the refractive index calculated for Al$_{0.5}$Ga$_{0.5}$As.

\begin{table}
    \centering
    \begin{tabular}{|c|c|}
    \hline
         Material & Refractive Index\\
         \hline
         GaAs & 3.491\\
         Al$_{0.9\rightarrow0.1}$Ga$_{0.1\rightarrow0.9}$As& 3.156\\
         Al$_{0.9}$Ga$_{0.1}$As& 2.939\\
         AlAs & 2.859\\
         AlO$_{x}$ & 1.8\\
         Si$_{3}$N$_{4}$ & 2.011\\
         SiO$_{2}$ & 1.47\\
         \hline
    \end{tabular}
    \caption{The refractive indices of the materials (at 4 K, 920~nm) used in this work.}
    \label{tab:refractive_index}
\end{table}

To optimize the SCQD photonic defect microcavity under different objectives and constraints, we used a multichannel ("physics-informed") Bayesian optimization (BO) scheme with Gaussian process surrogates. Bayesian optimization has been shown to locate global optima of complex functions in fewer iterations than other methods in benchmark studies~\cite{schneider2019benchmarking}. The multichannel approach constructs a separate surrogate for each simulation output, namely the resonance wavelength, $Q$ factor, PEE, and $F_{\mathrm{p}}$. This allows objectives such as maximizing the PEE or $Q$ factor to be combined with constraints such as keeping the resonance wavelength within a specified range or requiring a minimum PEE~\cite{sekulic2025physics}. Combining multiple outputs into a single objective function obscures information about their individual behavior. Retaining this information in separate surrogates can help the optimization converge in fewer iterations.

\section{Results and Discussion}

\subsection{Morphology of the Self-Induced Defect Cavities}

\begin{figure}[h!]
    \centering
    \includegraphics[width=1.0\linewidth]{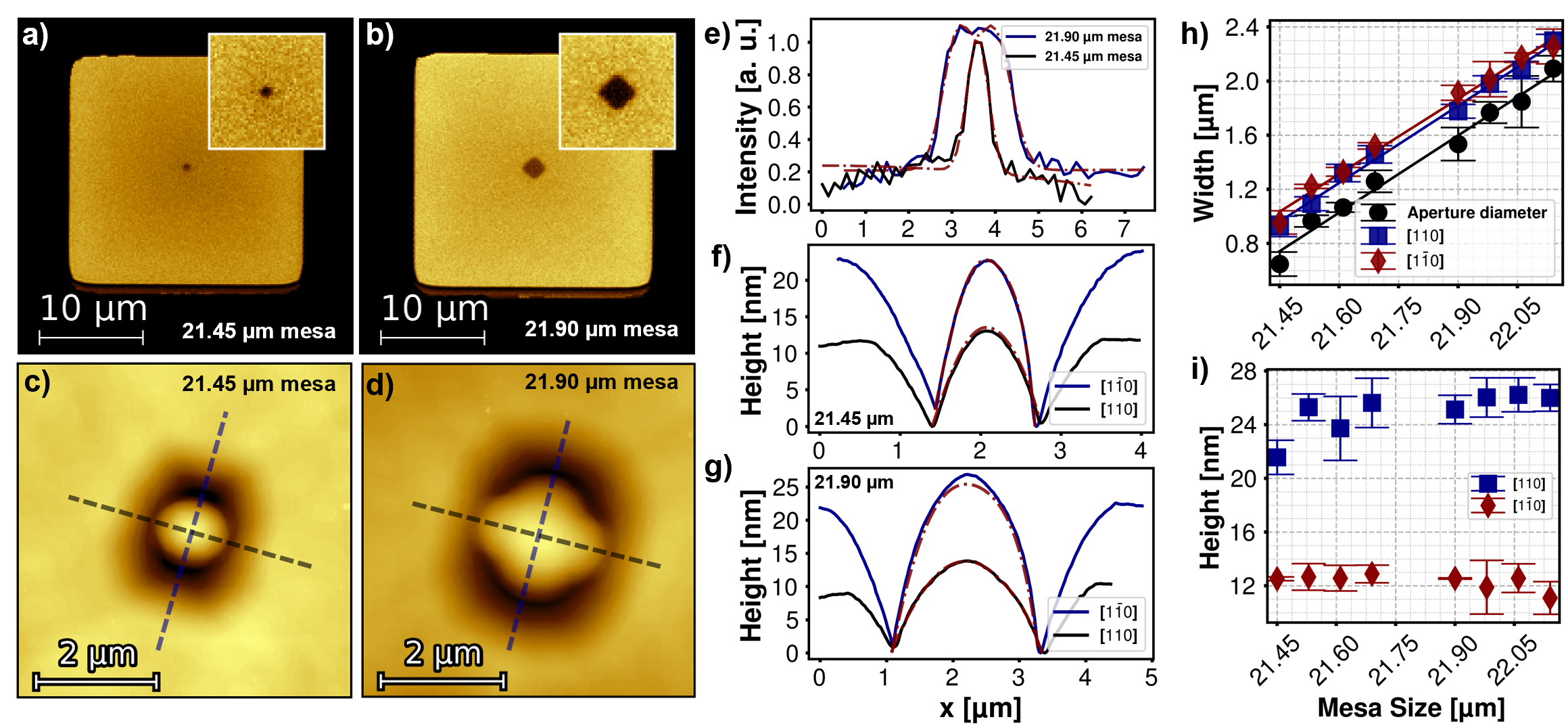}
    \caption{CLSM and atomic AFM characterization of intrinsic defects in an SCQD sample grown using the buried-stressor technique. (a,b) CLSM images of the 21.45~\textmu{}m (left) and 21.90~\textmu{}m (right) mesas. The insets show enlarged views of the oxide apertures. (c,d) AFM topography of the same mesas in the same order. Blue and black lines indicate the $[1\bar{1}0]$ and $[110]$ crystallographic directions, respectively. (e) CLSM intensity profiles across the smaller (black) and larger (blue) oxide apertures, with single- and double-Gaussian fits, respectively, shown in red. (f,g) AFM height profiles along $[1\bar{1}0]$ (blue) and $[110]$ (black) for the 21.45~\textmu{}m (top) and 21.90~\textmu{}m (bottom) mesas, with Gaussian fits in red. (h) Oxide aperture width (black) and intrinsic defect widths along $[1\bar{1}0]$ (red) and $[110]$ (blue) as functions of mesa size, with linear fits in the corresponding colors. (i) Intrinsic defect heights extracted from profiles along $[1\bar{1}0]$ (red) and $[110]$ (blue) as functions of mesa size.}
    \label{Morphology}
\end{figure}

To obtain morphological input from experiment for the numerical simulations, we grew a buried-stressor SCQD sample and characterized it before and after overgrowth with the active medium and the top GaAs cap. The growth procedure and layer structure are described in the Appendix.

We imaged the oxidized mesas using a KEYENCE VK-X 3050 confocal laser-scanning microscope equipped with a 661~nm laser. The measurements were performed with a $100\times$ objective with a numerical aperture of 0.95, following the approach described in Ref.~\cite{MP_BS}. Figure~\ref{Morphology}(a,b) shows CLSM images of the 21.45~\textmu{}m and 21.90~\textmu{}m mesas, respectively. The oxide apertures are resolved in both images, allowing us to extract intensity profiles across them. We fitted the profiles for the smaller and larger mesas with single- and double-Gaussian functions, respectively, as shown in Fig.~\ref{Morphology}(e). We determined the aperture widths from the full widths at half maximum (FWHM) of the fitted profiles. The aperture width increases linearly with mesa size, with a fitted slope of $(1.90 \pm 0.10)$ [Fig.~\ref{Morphology}(h)].

Following an approach similar to that in Ref.~\cite{SCQD_las}, we characterized the morphology of the self-induced defects by AFM after depositing an additional 235~nm of material on the sample examined by CLSM. The measurements are conducted using a Bruker Dimension FastScan with a TESPA-V2 tip in tapping mode. This technique provides the vertical resolution needed to measure the heights of small surface features in addition to their lateral widths. Figure~\ref{Morphology}(c,d) shows AFM topography of the 21.45~\textmu{}m and 21.90~\textmu{}m mesas, respectively. For each mesa, we extracted height profiles along the orthogonal crystallographic directions $[110]$ and $[1\bar{1}0]$. We fitted each profile with a single Gaussian and used its FWHM as the defect width. The profiles for the two mesas are shown in Fig.~\ref{Morphology}(f,g), respectively. The defect widths and heights differ between the two crystallographic directions which is attributed to the anisotropy in surface energetics and diffusion during epitaxial growth, which can favor material accumulation along $[110]$~\cite{ASAI_GaAsSurfKinAsymmetry, Kley_GaAsSurfKinAsymmetry}. The defect width increases linearly with mesa size, with fitted slopes of $(1.90 \pm 0.06)$ along $[110]$ and $(1.85 \pm 0.07)$ along $[1\bar{1}0]$. Both slopes are comparable to that of the oxide aperture width [Fig.~\ref{Morphology}(h)], indicating that the lateral extent of the defect is closely linked to the underlying aperture. For the simulations, we average the widths measured along the two crystallographic directions and retain their experimentally determined linear dependence on mesa size and we use a constant defect height of 18.5~nm. To extrapolate the defect width to larger overgrowth thicknesses, we use the observed increase in width of approximately 17\% after deposition of 235~nm of material.

\subsection{Cavity Simulation}

To reduce computational cost, we used Bayesian optimization to select layer thicknesses for oxide aperture widths of 500~nm and 900~nm. The cavity simulations use defect geometries derived from the morphology measurements. Spacer~1 is the GaAs layer immediately below the buried-stressor layer stack and spacer~2 is the GaAs layer immediately above the active region. The buried-stressor stack comprises a 30~nm AlAs layer between two 40~nm Al$_{0.9}$Ga$_{0.1}$As layers, with 10~nm compositionally graded Al$_{0.1(0.9)\rightarrow0.9(0.1)}$Ga$_{0.9(0.1)\rightarrow0.1(0.9)}$As layers at its top and bottom. The tuning layer is used later in the work to tune the resonance wavelength for the different top DBR mirror material systems. The whole structure is depicted in Fig.~\ref{schematics}.

\begin{figure}[h!]
    \centering
    \includegraphics[width=1\linewidth]{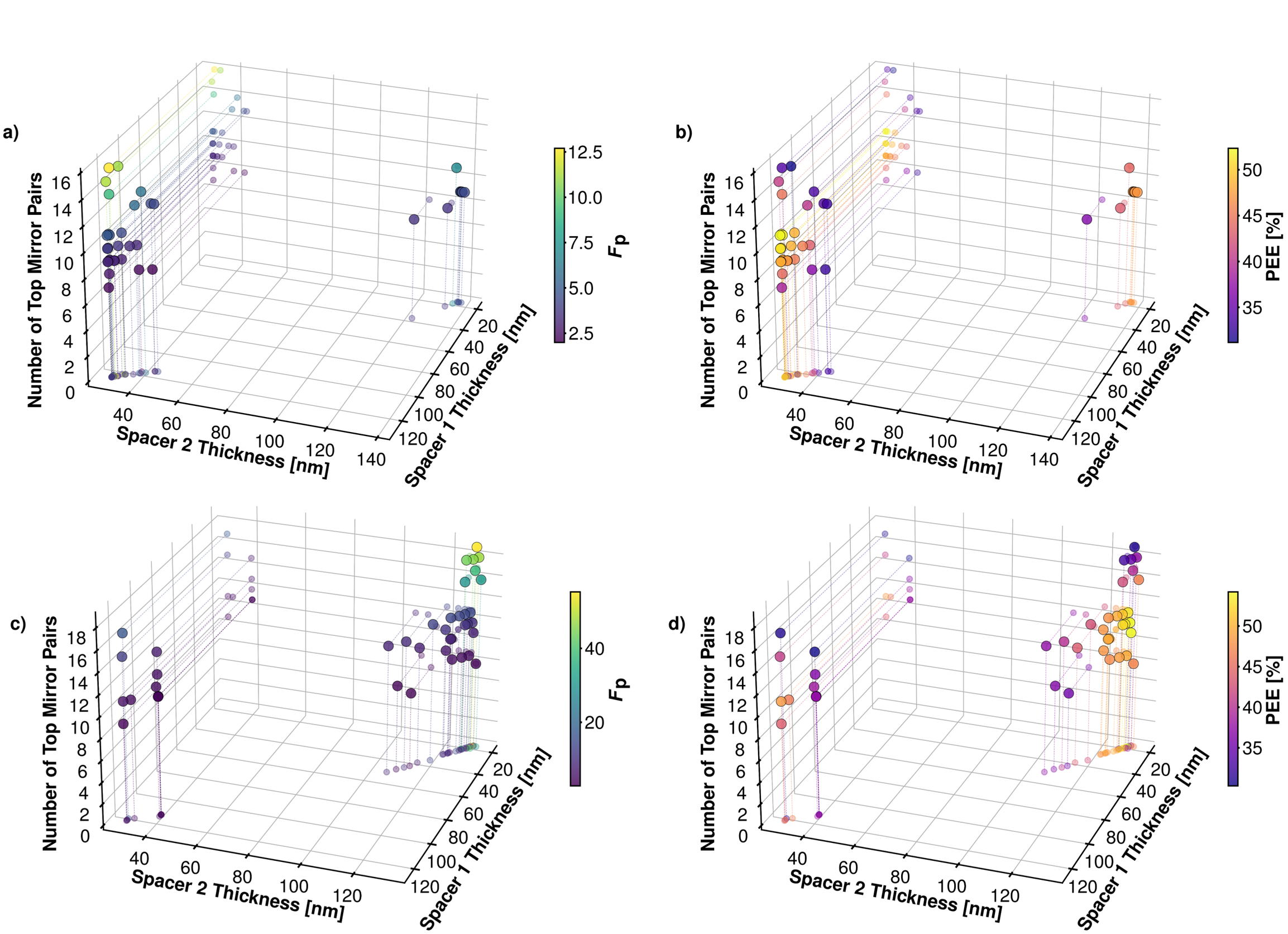}
   \caption{$F_{\mathrm{p}}$ and PEE (for $\mathrm{NA}=0.3$) as functions of the spacer layer thicknesses and the number of top DBR mirror pairs for oxide aperture widths of 500~nm (a,b) and 900~nm (c,d). The color scales indicate the values of the plotted quantities, and the lines serve as guides. The optimization identifies two distinct local maxima, one with a thin spacer~1 and a thick spacer~2, and the other combines a thick spacer~1 with a thin spacer~2.}
    \label{optimisation}
\end{figure}

We investigated two optimization objectives. First, we maximized PEE, a key metric for single-photon sources, while constraining the cavity resonance wavelength to $(920 \pm 1)$~nm. Second, we maximized the $Q$ factor, a key metric for microlasers, while imposing the same wavelength constraint and requiring a PEE of at least 30\%. We used the simulation data from the first optimization to pretrain the surrogate model for the second optimization. For every configuration investigated, the optimization identified two distinct local maxima. One combines a thin spacer~1 with a thick spacer~2, and the other combines a thick spacer~1 with a thin spacer~2. Figure~\ref{optimisation}(a,b) shows the $F_{\mathrm{p}}$ and PEE as functions of the number of top DBR mirror pairs for the 500~nm aperture. Figure~\ref{optimisation}(c,d) shows the corresponding results for the 900~nm aperture. Here, the number of the bottom and top DBR mirror pairs consisted of Al$_{0.9}$Ga$_{0.1}$As/GaAs and the number of the bottom pairs was fixed at 32.5.

\begin{figure}[h!]
    \centering
    \includegraphics[width=1\linewidth]{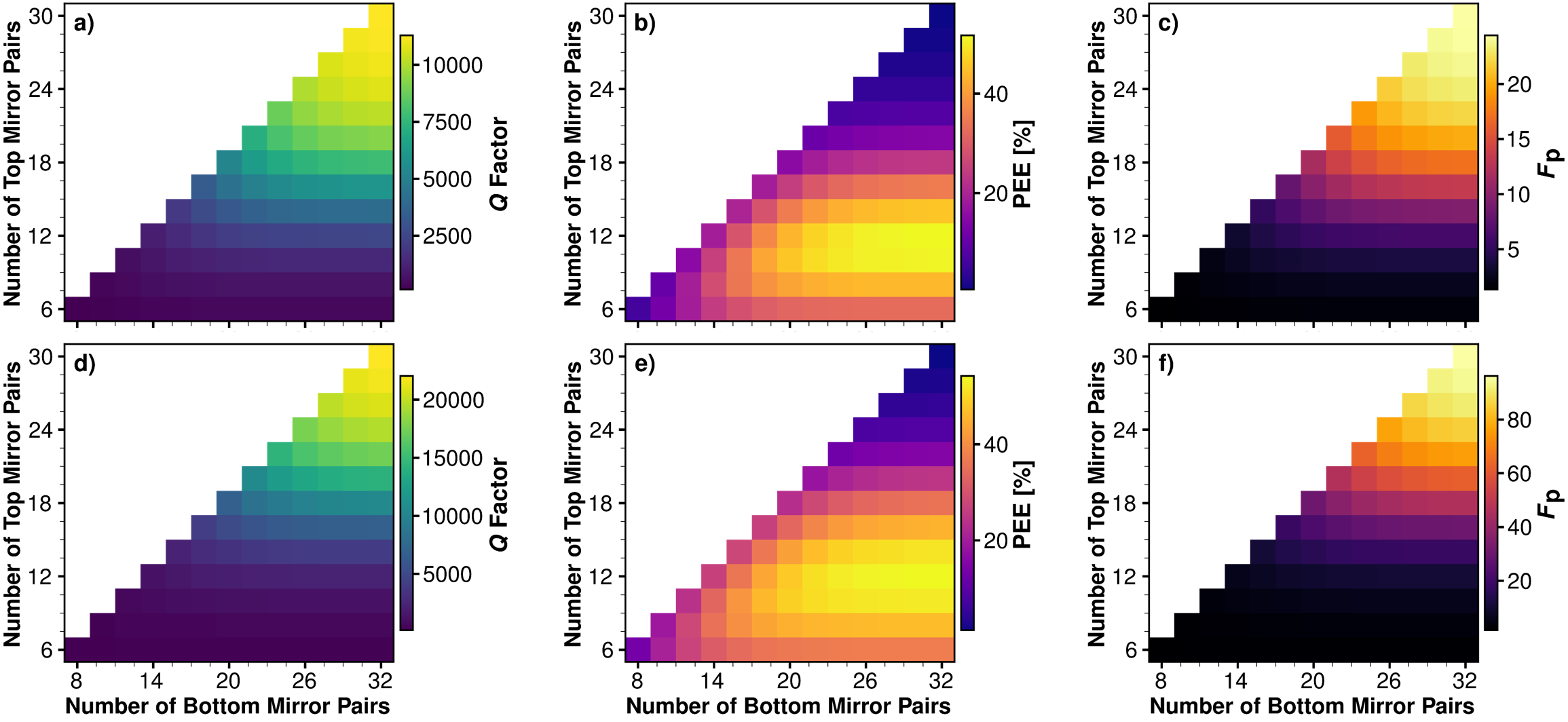}
   \caption{$Q$ factor, PEE (for $\mathrm{NA}=0.3$), and $F_{\mathrm{p}}$ as functions of the numbers of top and bottom DBR mirror pairs for oxide aperture widths of 500~nm (a--c) and 900~nm (d--f).}
    \label{DBR_scan}
\end{figure}

Using the optimized thicknesses of spacer~1 and spacer~2, we systematically varied the numbers of top and bottom Al$_{0.9}$Ga$_{0.1}$As/GaAs DBR mirror pairs to assess their effects on the $Q$ factor, PEE, and $F_{\mathrm{p}}$. The results for oxide aperture widths of 500~nm and 900~nm are shown in Fig.~\ref{DBR_scan}(a--c) and Fig.~\ref{DBR_scan}(d--f), respectively. For both aperture widths, the $Q$ factor and $F_{\mathrm{p}}$ increase as mirror pairs are added to either the top or the bottom DBR mirror pairs, consistent with enhanced optical confinement and reduced mirror losses. The peak PEE levels off at approximately 32 bottom DBR mirror pairs. As the number of top DBR mirror pairs increases, the PEE reaches a maximum at an intermediate pair count of about 12 and then decreases as outcoupling through the top mirror is reduced. The 900~nm aperture yields higher maximum $Q$ and $F_{\mathrm{p}}$ than the 500~nm aperture, and the two apertures achieve nearly identical peak PEE.

\begin{figure}[h!]
    \centering
    \includegraphics[width=1\linewidth]{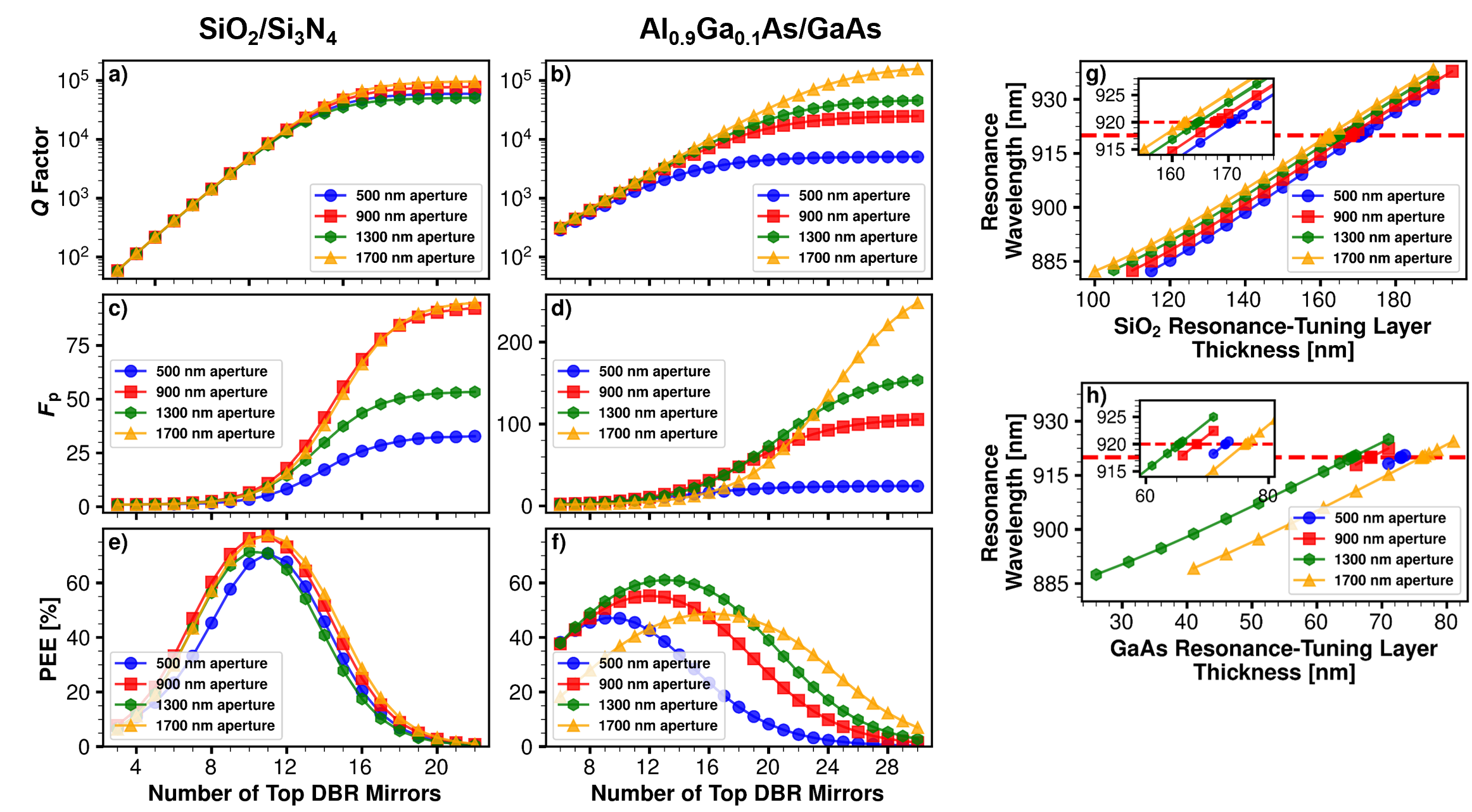}
   \caption{Comparison of SiO$_2$/Si$_3$N$_4$ (left column) and Al$_{0.9}$Ga$_{0.1}$As/GaAs (right column) top DBR mirrors. Panels (a,b), (c,d), and (e,f) show the $Q$ factor, $F_{\mathrm{p}}$, and PEE (for $\mathrm{NA}=0.3$), respectively, as functions of the number of top DBR mirror pairs. Panels (g,h) show the real part of the resonance wavelength, $\Re(\lambda)$, as a function of the SiO$_2$ and GaAs tuning layer thicknesses, respectively. The number of top DBR mirror pairs is fixed at 13 for SiO$_2$/Si$_3$N$_4$ in (g) and 21 for Al$_{0.9}$Ga$_{0.1}$As/GaAs in (h). The target resonance wavelength is 920~nm.}
    \label{Series3_comp}
\end{figure}

In the following, we investigate how the choice of top DBR materials affects the cavity performance. We compare dielectric SiO$_2$/Si$_3$N$_4$ and III--V semiconductor Al$_{0.9}$Ga$_{0.1}$As/GaAs top DBR mirrors to assess how their different refractive-index contrasts influence the cavity $Q$ factor, $F_{\mathrm{p}}$, and PEE. The results are shown in Fig.~\ref{Series3_comp}.

For this comparison, we retain the previously optimized thickness of spacer~1. Spacer~2 is set to 64~nm, which represents a realistic GaAs capping layer thickness of the active region after the overgrowth [Ref.~\cite{MP_BS}]. We then insert a SiO$_2$ or GaAs tuning layer directly above spacer~2 and beneath the corresponding SiO$_2$/Si$_3$N$_4$ or Al$_{0.9}$Ga$_{0.1}$As/GaAs top DBR to control the cavity resonance for the individual material systems. Choosing the tuning layer material to match the respective mirror system further ensures material compatibility at the interface, while providing an additional degree of freedom to compensate for differences in the optical properties of the two DBR systems. The resonance wavelength varies linearly with the thickness of the SiO$_2$ layer [Fig.~\ref{Series3_comp}(g)] and the GaAs layer [Fig.~\ref{Series3_comp}(h)], allowing both designs to be tuned to the target wavelength of 920~nm.

For both material systems, the $Q$ factor increases with the number of mirror pairs as vertical photon loss through the top mirror decreases. For the SiO$_2$/Si$_3$N$_4$ DBR, the $Q$ factor reaches approximately \num{61000}, \num{81000}, \num{51000}, and \num{96000} for oxide aperture widths of 500, 900, 1300, and 1700~nm, respectively. Adding pairs beyond 16 yields negligible gains for all four aperture widths [Fig.~\ref{Series3_comp}(a), logarithmic scale]. The Al$_{0.9}$Ga$_{0.1}$As/GaAs DBR requires more pairs for the $Q$ factor to approach saturation, particularly for wider apertures. The maximum $Q$ factors for this mirror system vary more strongly with aperture width, reaching \num{5000}, \num{25000}, \num{46000}, and \num{158000}, respectively, for the same four aperture widths [Fig.~\ref{Series3_comp}(b)].

The larger relative refractive-index contrast of the SiO$_2$/Si$_3$N$_4$ DBR produces a wider stopband of 183 nm compared to 101 nm for the conventional III/V DBR and allows it to reach high reflectivity with fewer mirror pairs. Once leakage through the top mirror becomes small, adding pairs has little effect on the total cavity loss and hence on the $Q$ factor. The aperture width also affects cavity losses by changing the transverse confinement of the optical mode and its overlap with the surrounding material. The stronger variation of the maximum $Q$ factor with aperture width in the Al$_{0.9}$Ga$_{0.1}$As/GaAs designs is consistent with a greater sensitivity to these aperture-dependent losses.

The $F_{\mathrm{p}}$ shows a similar dependence on the number of top DBR mirror pairs to that of the $Q$ factor. For the SiO$_2$/Si$_3$N$_4$ mirror system, it increases rapidly around 13 mirror pairs, reaching approximately 95 for both the 900~nm and 1700~nm apertures. The lowest value, approximately 33, is obtained for the 500~nm aperture, while the 1300~nm aperture yields a $F_{\mathrm{p}}$ of approximately 53. These results are shown in Fig.~\ref{Series3_comp}(c).

For the Al$_{0.9}$Ga$_{0.1}$As/GaAs mirrors, the $F_{\mathrm{p}}$ depends more strongly on the oxide aperture width, reaching 24, 106, 154, and 248 for the 500, 900, 1300, and 1700~nm apertures, respectively [Fig.~\ref{Series3_comp}(d)]. The smaller mode volumes of the Al$_{0.9}$Ga$_{0.1}$As/GaAs cavities contribute to the higher $F_{\mathrm{p}}$ observed for the three larger apertures. The calculated mode volumes are given in the Appendix.

For both top DBR material systems, the PEE varies nonmonotonically with the number of mirror pairs. With the SiO$_2$/Si$_3$N$_4$ DBR, the PEE peaks at 11 mirror pairs for all four aperture widths, reaching 70.7\%, 77.2\%, 71.4\%, and 77.6\% for the 500, 900, 1300, and 1700~nm apertures, respectively [Fig.~\ref{Series3_comp}(e)]. The peak efficiency thus varies only modestly with aperture width.

For the Al$_{0.9}$Ga$_{0.1}$As/GaAs DBR, both the peak PEE and the number of pairs at which it occurs depend more strongly on the aperture width. In order of increasing aperture width, the efficiencies peak at 47.1\%, 55.3\%, 61.1\%, and 48.7\% for 9, 12, 13, and 16 mirror pairs, respectively [Fig.~\ref{Series3_comp}(f)]. For both material systems, adding pairs beyond the optimum increases the top mirror reflectivity, reducing photon outcoupling and lowering the PEE which reflects a trade-off between maximum light-matter coupling and source brightness as discussed in the following.

The highest $Q$ factors and $F_{\mathrm{p}}$ occur at top DBR pair counts for which PEE is substantially reduced. The relative performance of the two material systems therefore depends on the balance between these metrics at a given mirror configuration. SiO$_2$/Si$_3$N$_4$ DBR mirrors combine high PEE with appreciable $Q$ factors and $F_{\mathrm{p}}$ using relatively few mirror pairs, making them attractive for efficient single-photon sources. For larger apertures, Al$_{0.9}$Ga$_{0.1}$As/GaAs DBRs can achieve higher $Q$ factors and $F_{\mathrm{p}}$ with lower PEE, making them particularly promising candidates for high-$\beta$ microlasers.

For both material systems, optimized designs that meet the PEE ($\geq 50\%$) and $Q$~factor ($Q \geq 10^4$) criteria exhibit slightly lower, yet comparable, $Q$ factors to those reported for micropillars ($Q \approx 10^{4-5}$)~\cite{StoltzMP_Q, Reitzenstein2007_APL} and other fabricated photonic defect cavities ($Q$ on the order of $10^3$ to $10^4$)~\cite{MichlerSPSDefect, ReviewQ_microcavities}. The simulated extraction efficiencies for the SiO$_2$/Si$_3$N$_4$ designs of 70.7\%--77.6\% are also comparable to values in the range of 65\%--74\% measured for QDs in micropillar~\cite{Ding_2016_PRL_micropillar, UnsleberPillarEE, Somaschi2016EE} and photonic defect cavities~\cite{MaierDefectEE}.

\begin{figure}[h!]
    \centering
    \includegraphics[width=0.6\linewidth]{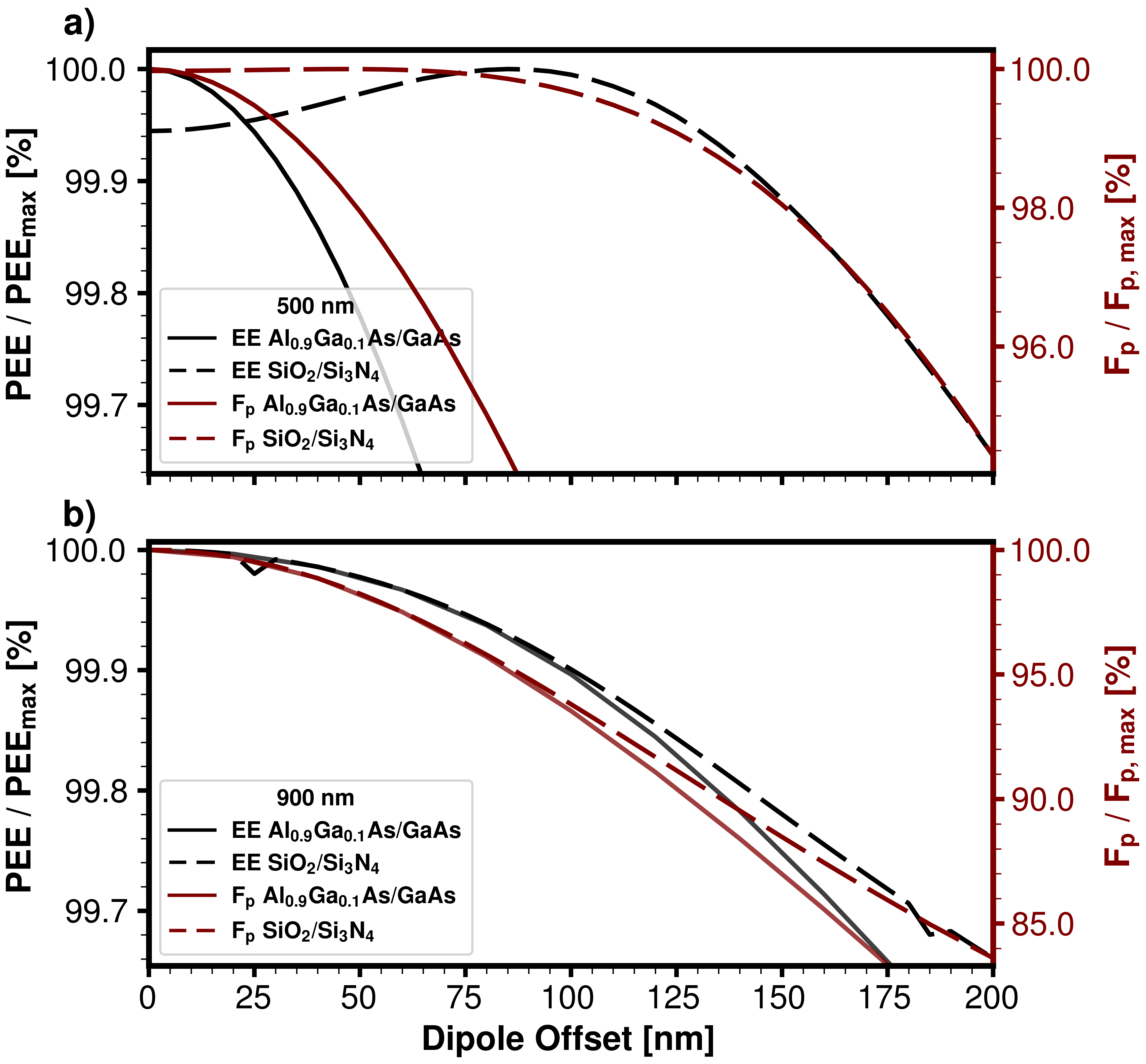}
   \caption{PEE (for $\mathrm{NA}=0.3$) and $F_{\mathrm{p}}$ as functions of the lateral displacement of the emitter dipole from the center of the photonic defect cavity for Al$_{0.9}$Ga$_{0.1}$As/GaAs and SiO$_2$/Si$_3$N$_4$ top DBR. Panel (a) shows results for a 500~nm oxide aperture and panel (b) shows results for a 900~nm aperture.}
    \label{Dip_Offset}
\end{figure}

To assess the impact of emitter positioning variations during buried-stressor SCQD growth, we investigate how lateral displacement of the emitter dipole from the center of the photonic defect cavity affects the PEE and $F_{\mathrm{p}}$. The analysis covers oxide aperture widths of 500~nm and 900~nm for both top DBR material systems [Fig.~\ref{Dip_Offset}]. At each displacement, we average the results for two orthogonal in-plane dipole orientations. For the cylindrically symmetric cavity model, the averaged response depends only on the radial distance from the cavity axis.

Figure~\ref{Dip_Offset}(a) shows the PEE and $F_{\mathrm{p}}$ as functions of the lateral dipole offset for the 500~nm oxide aperture with Al$_{0.9}$Ga$_{0.1}$As/GaAs and SiO$_2$/Si$_3$N$_4$ top DBR. Figure~\ref{Dip_Offset}(b) shows the corresponding results for the 900~nm aperture. For cavities with Al$_{0.9}$Ga$_{0.1}$As/GaAs top DBR, the PEE depends only weakly on the dipole offset. As the offset increases from 0 to 200~nm, which is a lateral emitter-to-CBG displacement range recently reported for buried stressor SCQDs integrated into CBG resonators [Ref. \cite{Gaur2026}], the PEE decreases only by approximately 3\% for the 500~nm aperture and by even less for the 900~nm aperture. The $F_{\mathrm{p}}$ is more sensitive to displacement, with a similar relative decrease for both aperture widths. At an offset of 200~nm, it falls to approximately 80\% of its maximum value for both apertures.

For cavities with SiO$_2$/Si$_3$N$_4$ top DBR, the PEE remains nearly constant over the investigated range of lateral dipole offsets for both the 500~nm and 900~nm oxide apertures. The normalized $F_{\mathrm{p}}$ decreases less with displacement than in cavities with Al$_{0.9}$Ga$_{0.1}$As/GaAs top DBR, particularly for the 500~nm aperture. For the 900~nm aperture, the decrease is more pronounced, with the $F_{\mathrm{p}}$ falling to approximately 84\% of its maximum at an offset of 200~nm. The difference between the two apertures indicates that the tolerance of the Purcell enhancement to lateral emitter displacement depends on the defect geometry.

Focusing on the 500~nm oxide aperture, which typically promotes the formation of a single SCQD above the buried stressor [Refs.~\cite{Pod2024, MP_BS}], we observe that lateral dipole displacements of up to 50~nm have a negligible effect on both PEE and the $F_{\mathrm{p}}$. With the SiO$_2$/Si$_3$N$_4$ top DBR, the PEE remains close to its maximum for displacements of up to 100~nm. At larger offsets ($\geq 150$~nm), the PEE changes little for either mirror system. At 200~nm, the $F_{\mathrm{p}}$ decreases by approximately 20\% for the Al$_{0.9}$Ga$_{0.1}$As/GaAs DBR and by approximately 5\% for the SiO$_2$/Si$_3$N$_4$ DBR.

For the 900~nm aperture, which leads typically to the formation of small ensemble of SCQDs above the buried stressor, displacements of up to 50~nm likewise have little effect on either metric. The PEE remains nearly constant across the investigated offset range for both mirror systems. At 200~nm, the $F_{\mathrm{p}}$ retains approximately 80\% of its maximum value for the Al$_{0.9}$Ga$_{0.1}$As/GaAs DBR and 84\% for the SiO$_2$/Si$_3$N$_4$ DBR. The $F_{\mathrm{p}}$ decreases as the dipole moves away from the field maximum and its spatial overlap with the confined cavity mode is reduced. The weaker dependence on emitter position for the 500~nm aperture with the SiO$_2$/Si$_3$N$_4$ top DBR is consistent with its larger calculated mode volume. A broader lateral field profile would account for both the lower peak $F_{\mathrm{p}}$ and its greater tolerance to lateral emitter displacement.

Overall, the simulated photonic defect cavities show considerable tolerance to lateral emitter displacement. For the 500~nm aperture, offsets on the order of 10~nm, as expected for SCQDs nucleated above apertures of this size, have a negligible effect on both PEE and the $F_{\mathrm{p}}$~\cite{MP_BS}. For the 900~nm aperture, the expected offsets are on the order of 100~nm~\cite{MP_BS}. The PEE remains nearly constant across the investigated range, and the $F_{\mathrm{p}}$ decreases by approximately 16--20\% at the largest offset of 200~nm, depending on the top DBR material. This tolerance suggests that both mirror systems can accommodate the emitter-position variations expected for low-density SCQDs grown above 500~nm apertures and higher-density SCQDs grown above 900~nm apertures. The simulated offset dependence also suggests that the buried-stressor cavities are less sensitive to lateral emitter displacement than the reported CBG~\cite{Gain_eCBG, Rickert_CBG_OE} and waveguide cavity designs~\cite{Chu_waveguides, Gur_WG_misalignment}.

\begin{figure}[h!]
    \centering
    \includegraphics[width=0.8\linewidth]{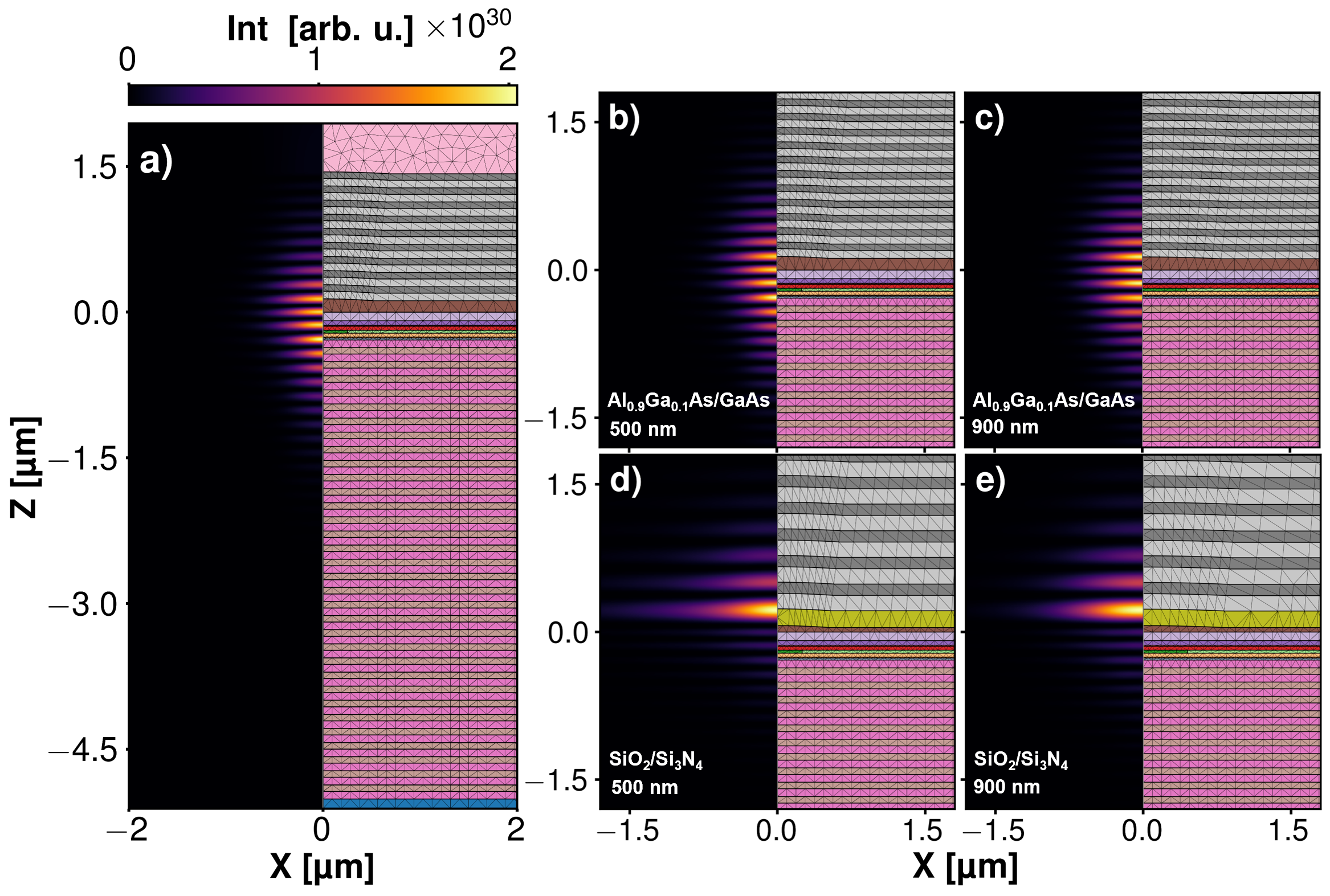}
   \caption{Simulated electric-field intensity distributions in the photonic defect microcavities. (a) Cross section of the full simulated structure with a 500~nm oxide aperture and an Al$_{0.9}$Ga$_{0.1}$As/GaAs top DBR. (b,c) On-resonance intensity distributions near the defect for Al$_{0.9}$Ga$_{0.1}$As/GaAs top DBRs with 500~nm and 900~nm oxide apertures, respectively. (d,e) Corresponding distributions for SiO$_2$/Si$_3$N$_4$ top DBRs.}
    \label{Mode_Intensity}
\end{figure}

Figure~\ref{Mode_Intensity} shows the simulated electric-field intensity distributions of the simulated photonic defect microcavities. Panel (a) shows the field across the full cavity structure for a 500~nm oxide aperture and an Al$_{0.9}$Ga$_{0.1}$As/GaAs top DBR, revealing strong confinement of the resonant mode within the active region. Panels (b,c) show the field distributions for oxide aperture widths of 500~nm and 900~nm, respectively, with Al$_{0.9}$Ga$_{0.1}$As/GaAs top DBR. Panels (d,e) show the corresponding distributions for cavities with SiO$_2$/Si$_3$N$_4$ top DBRs.

For cavities with Al$_{0.9}$Ga$_{0.1}$As/GaAs top DBR, the electric-field intensity is strongly localized near the interface between the oxide aperture and the top mirror. The resonant mode also exhibits strong vertical confinement [Fig.~\ref{Mode_Intensity}(b,c)]. In contrast, for cavities with SiO$_2$/Si$_3$N$_4$ top DBR, the field extends farther laterally, forming broader lobes [Fig.~\ref{Mode_Intensity}(d,e)]. The mode remains vertically confined, with its intensity maximum near the interface between spacer~2 and the active region. The greater lateral extent of the field is consistent with the weaker dependence of the $F_{\mathrm{p}}$ on lateral dipole displacement [Fig.~\ref{Dip_Offset}] for the cavities with SiO$_2$/Si$_3$N$_4$ top DBR.

In all configurations shown in Fig.~\ref{Mode_Intensity}(b--e), the resonant mode is strongly localized near the active region, with limited penetration into the surrounding layers. For each top DBR material system, the 500~nm and 900~nm oxide apertures yield similar field-intensity profiles and spatial extents. This similarity indicates that the photonic defect cavity maintains strong mode confinement across the two aperture widths studied.

\begin{figure}[h!]
    \centering
    \includegraphics[width=1.\linewidth]{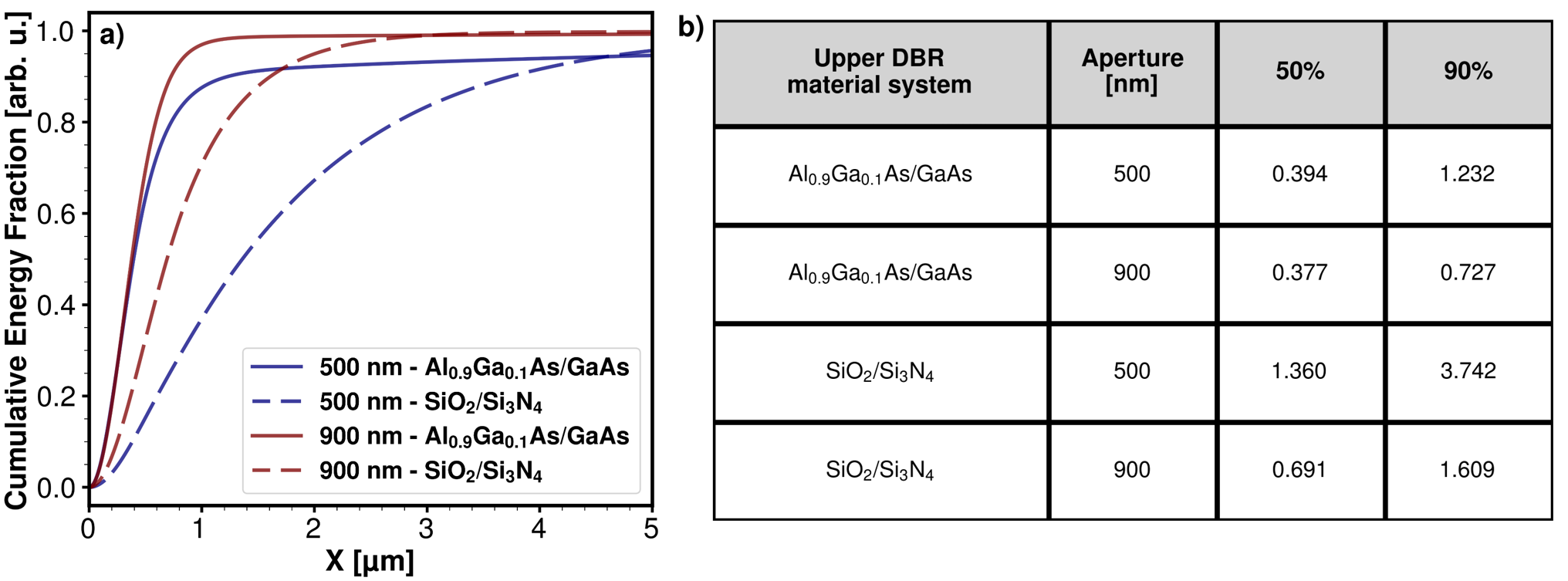}
   \caption{(a) Cumulative radial energy distribution of the cavity modes for two upper DBR material systems, Al$_{0.9}$Ga$_{0.1}$As/GaAs (solid lines) and SiO$_2$/Si$_3$N$_4$ (dashed lines), for aperture sizes of 500 nm (blue) and 900 nm (red). The curves illustrate the differences in lateral energy confinement, with the Al$_{0.9}$Ga$_{0.1}$As/GaAs DBR exhibiting significantly stronger localization around the cavity center. (b) The radial distances from the cavity center that contain 50\% and 90\% of the total mode energy. The stronger lateral confinement results in a smaller effective mode volume, contributing to an increased~$F_{\mathrm{p}}$.}
    \label{cummulative_rad_E}
\end{figure}

To investigate the lateral confinement of the different materials systems in detail, we show the cumulative radial energy distributions in Fig.~\ref{cummulative_rad_E}(a) for both material systems and for 500~nm and 900~nm aperture widths.

The Al$_{0.9}$Ga$_{0.1}$As/GaAs DBR mirrors provide significantly stronger lateral confinement than the SiO$_2$/Si$_3$N$_4$ DBR mirrors. This is most pronounced for the 500~nm aperture, where the radius required to contain 90\% of the cumulative mode energy is approximately three time larger for the SiO$_2$/Si$_3$N$_4$ DBR mirrors [Fig.~\ref{cummulative_rad_E}(b)]. The stronger lateral confinement for Al$_{0.9}$Ga$_{0.1}$As/GaAs DBR mirrors results in a smaller effective mode volume, which favors a higher $F_{\mathrm{p}}$. In case of the SiO$_2$/Si$_3$N$_4$ system, the $F_{\mathrm{p}}$ is then further reduced by the higher $Q$ factor across the aperture sizes [Fig.~\ref{Series3_comp}(a)].

The observed differences in PEE between the two material systems can also be understood from their respective cumulative energy distributions. The PEE remains nearly constant across the investigated aperture sizes for the SiO$_2$/Si$_3$N$_4$ DBR mirrors [Fig.~\ref{Series3_comp}(e)], in contrast to the Al$_{0.9}$Ga$_{0.1}$As/GaAs DBR mirrors [Fig.~\ref{Series3_comp}(f)]. This difference is related to the distinct lateral confinement provided by the two DBR material systems. Since the Al$_{0.9}$Ga$_{0.1}$As/GaAs DBR supports significantly more localized cavity modes, changes in aperture size have a stronger influence on the coupling between the cavity mode and the radiative extraction channels. For the SiO$_2$/Si$_3$N$_4$ system, the broader radial energy distribution makes the extraction process less sensitive to changes in the aperture geometry.

\section{Conclusion}

In conclusion, we have presented a comprehensive investigation and numerical optimization of self-induced photonic defect microcavities based on the buried-stressor method, with the aim of developing an efficient and robust platform for SCQD-based nanophotonic light sources. The key advantage of this approach is that it combines spatial control of emitter nucleation with the formation of a self-aligned optical cavity. The buried stressor thus provides the spatial alignment typically achieved through additional fabrication or positioning steps in conventional microcavities. By combining experimental morphological characterization with rigorous electromagnetic simulations, we established an experimentally informed geometrical model of the intrinsic defects and used it as the basis for cavity design and optimization.

The optimization results show that the cavity performance depends strongly on the oxide aperture width, spacer layer thicknesses, and the number and material composition of the DBR mirror pairs. The SiO$_2$/Si$_3$N$_4$ dielectric mirrors offer a favorable balance between cavity quality and photon extraction, with simulated extraction efficiencies of up to 77.6\% into $\mathrm{NA}=0.3$, along with substantial Purcell enhancement and high $Q$ factors. In comparison, the Al$_{0.9}$Ga$_{0.1}$As/GaAs semiconductor mirrors enable substantially higher $Q$ and $F_{\mathrm{p}}$ for larger apertures and generally yield lower extraction efficiencies. Cavities with these mirrors are also more sensitive to the oxide aperture width. Both material systems offer configurations that combine $Q$ factors above $10^4$ with extraction efficiencies of at least 50\%, demonstrating their potential for efficient quantum light generation.


The investigation of lateral emitter displacement demonstrates that the proposed cavities tolerate the positioning variations expected during SCQD growth. Lateral displacements of up to 200 nm have only a minor effect on PEE and Purcell enhancement. The simulated electric-field distributions further show that the resonant mode remains strongly localized near the active region across the aperture widths and mirror configurations examined.

Overall, buried-stressor-induced photonic defect cavities offer a route to scalable, monolithically integrated SCQD light sources. By intrinsically linking optical defect formation to QD positioning, the approach simplifies post-growth processing. A single epitaxial overgrowth step could enable the integration of cavity-enhanced single-photon sources and microlasers on the same wafer by forming individual SCQDs for single-photon emission and higher-density SCQD regions for optical gain. This flexibility, together with the simulated PEE, $F_{\mathrm{p}}$, and tolerance to emitter displacement, supports the development of both device types on a common epitaxial platform.

\section*{Acknowledgments}

The authors acknowledge financial support from the German Federal Ministry of Education and Research (BMBF) via the project MultiCoreSPS (Grant No. 16KIS1819K).

\appendix

\section{Sample Growth}
\label{growth_SI}

The semiconductor heterostructure was grown by metal-organic chemical vapor deposition (MOCVD) in a horizontal Aixtron 200/4 reactor. Trimethylgallium (TMGa), trimethylindium (TM), and trimethylaluminum (TMAl) served as group III precursors, and arsine (AsH$_3$) and \textit{tert}-butylarsine (TBA) served as group V precursors. Silane (SiH$_4$) and dimethylzinc (DMZn) were used as the $n$- and $p$-type dopant precursors, respectively. Hydrogen (H$_2$) was used as the carrier gas throughout epitaxial growth.

After native oxide desorption in an AsH$_3$-rich atmosphere, a 350~nm GaAs:Si buffer layer was grown on a GaAs:Si (001) substrate. The bottom distributed Bragg reflector (DBR) was then grown with 32.5 mirror pairs of alternating 77.4~nm Al$_{0.9}$Ga$_{0.1}$As:Si and 66.8~nm GaAs:Si layers, followed by a 151~nm GaAs:Si spacer. The stressor stack was deposited in the following growth order. A 10~nm graded Al$_{0.1\rightarrow0.9}$Ga$_{0.9\rightarrow0.1}$As layer was followed by a 30~nm AlAs layer between two 40~nm Al$_{0.9}$Ga$_{0.1}$As layers and then by a 10~nm graded Al$_{0.9\rightarrow0.1}$Ga$_{0.1\rightarrow0.9}$As layer. Finally, a 50~nm GaAs layer was deposited. All layers in this growth stage were deposited at 660~$^\circ$C.

The sample was removed from the reactor for cleanroom processing and fabrication of the stressor mesas. A 0.5~\textmu{}m-thick layer of AZ~nLOF~2070 photoresist was spin-coated at 4000~rpm and baked at 110~$^\circ$C for 60~s. Square mesas were patterned by electron-beam lithography (EBL). After exposure, the sample was baked at 110~$^\circ$C for 60~s and developed in AZ~726~MIF for 15~s.

The mesas were anisotropically etched in a Sentech SI~500 inductively coupled plasma reactive-ion etching (ICP-RIE) system to expose the buried AlAs layer. The inductively coupled plasma (ICP) and capacitively coupled plasma (CCP) powers were set to 100~W and 40~W, respectively. The electrode temperature was 20~$^\circ$C, the bias voltage ranged from 150 to 230~V, and the chamber pressure was 0.08~Pa. Cl$_2$ and BCl$_3$ were supplied at 1.3 and 4.3~sccm, respectively, and Ar was supplied at 1.1~sccm for the physical component of the etch. The sample was mounted on an Al$_2$O$_3$ chuck with a constant He backside pressure of 1000~Pa.

After etching, the sample was cleaned with warm AZ~910 photoresist remover and rinsed with deionized water. The buried AlAs layer was then laterally oxidized in an oxidation oven at 405~$^\circ$C for 20~min, using water vapor as the oxidant and N$_2$ as the carrier gas. The resulting oxide aperture modified the strain profile at the sample surface, guiding QD nucleation and leading to the formation of the self-induced defect during overgrowth. Before the second growth step, surface oxides were removed by immersing the sample in 37\% HCl for 15~s, followed by a thorough rinse with deionized water.

The sample was returned to the MOCVD reactor. Following oxide desorption, an 80~nm GaAs layer was grown at 615~$^\circ$C. The temperature was then lowered to 500~$^\circ$C, and 2.8 monolayers (ML) of In$_{0.52}$Ga$_{0.48}$As were deposited at a V/III ratio of 1.5. Growth was interrupted for 68~s while the TBA flow was held at 2~sccm. The QDs were capped with 1~nm of GaAs, followed by an In desorption step at 615~$^\circ$C for 150~s. Finally, a 142~nm GaAs layer and a 13~nm GaAs:Zn layer were grown.

\section{Mode Volumes}
\label{app:mode-volumes}

\begin{figure}[h!]
    \centering
    \includegraphics[width=0.8\linewidth]{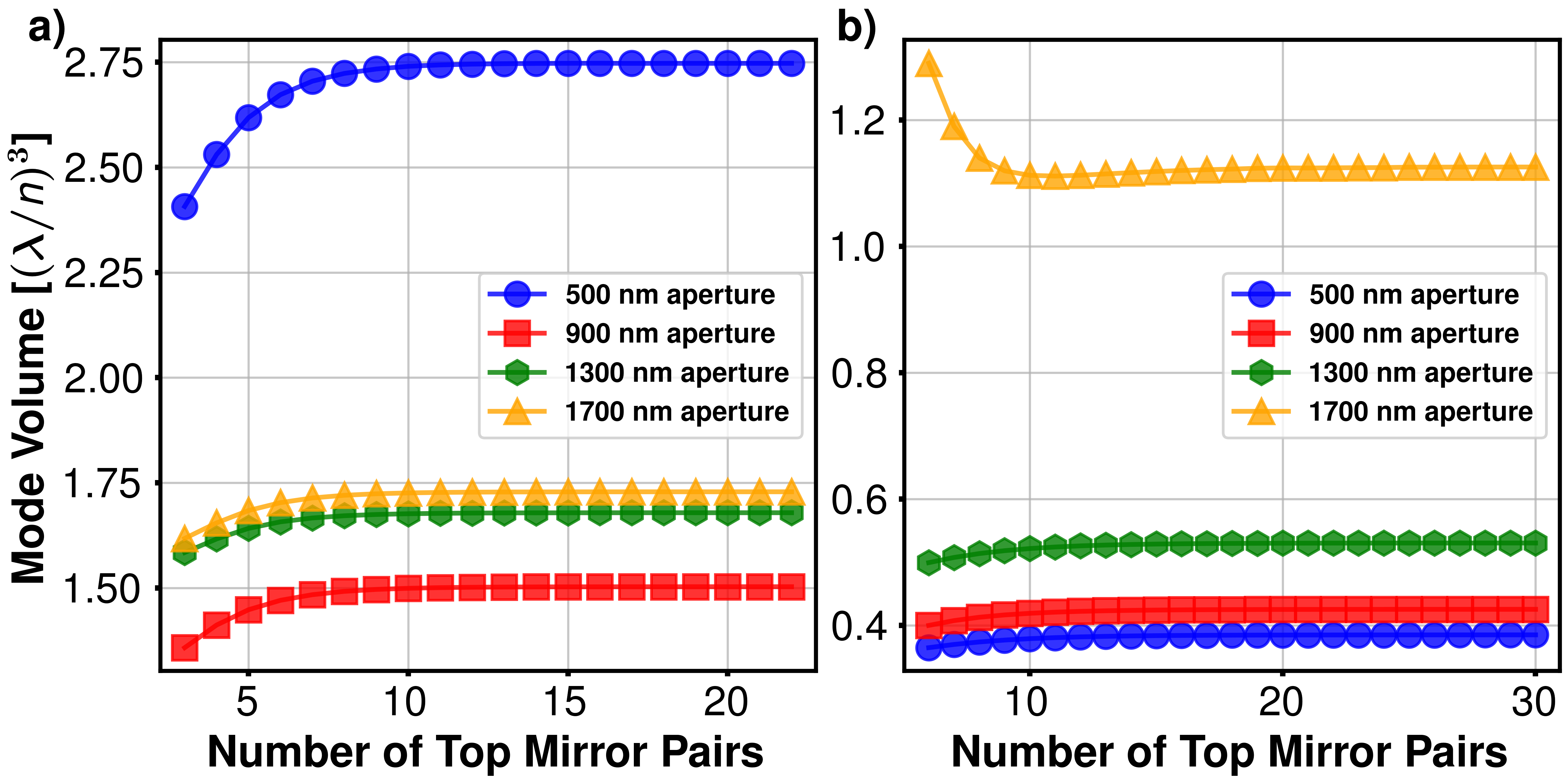}
   \caption{Comparison of mode volumes for all apertures for different material systems. (a) The evolution of mode volume with the number of top SiO$_{2}$/Si$_{3}$N$_{4}$ DBR mirror pairs. (b) The evolution of mode volume with the number of top Al$_{0.9}$Ga$_{0.1}$As/GaAs DBR mirror pairs.}
    \label{modeV}
\end{figure}
Figure~\ref{modeV} shows the calculated mode volumes in units of $(\lambda/n)^3$. For both top DBR material systems, the mode volume initially increases rapidly with the number of mirror pairs and then approaches saturation.
For the SiO$_2$/Si$_3$N$_4$ mirrors [Fig.~\ref{modeV}(a)], the 500~nm aperture yields the largest saturation value of 2.75, and the 900~nm aperture yields the smallest value of 1.50. The saturation values for the 1300~nm and 1700~nm apertures are 1.68 and 1.73, respectively.
For the Al$_{0.9}$Ga$_{0.1}$As/GaAs mirrors [Fig.~\ref{modeV}(b)], the saturation mode volume increases with oxide aperture width, reaching 0.38, 0.43, 0.53, and 1.29 for the 500, 900, 1300, and 1700~nm apertures, respectively.


\end{document}